\documentclass[conference,letterpaper]{IEEEtran}

\usepackage{cite}
\usepackage{graphicx}
\usepackage{amsmath,amssymb}
\usepackage{url}
\usepackage{booktabs}
\usepackage{array}
\usepackage{orcidlink}
\hypersetup{hidelinks}
\makeatletter
\renewcommand\section{\@startsection{section}{1}{\z@}%
  {0.9ex plus 0.6ex minus 0.3ex}%
  {0.35ex plus 0.35ex minus 0ex}%
  {\normalfont\normalsize\centering\scshape}}
\renewcommand\subsection{\@startsection{subsection}{2}{\z@}%
  {0.9ex plus 0.6ex minus 0.3ex}%
  {0.35ex plus 0.25ex minus 0ex}%
  {\normalfont\normalsize\itshape}}
\makeatother

\newcommand{\ForecastAnchorBrier}{0.01491}
\newcommand{\ResidualRiskBrier}{0.01280}
\newcommand{\ForecastAnchorECE}{0.04476}
\newcommand{\ResidualRiskECE}{0.01497}
\newcommand{\ResidualBrierDelta}{-0.00211}
\newcommand{\ResidualBrierDeltaLower}{-0.00242}
\newcommand{\ResidualBrierDeltaUpper}{-0.00178}

\graphicspath{{figures/}}

\title{Feedback-Calibrated Predictive Multi-Link Control for Deadline-Reliable UAV TN/HAPS Connectivity}

\author{
    \IEEEauthorblockN{
        Qiuheng Zhou\IEEEauthorrefmark{1},
        Mohammad Asif Habibi\orcidlink{0000-0001-9874-0047}\IEEEauthorrefmark{1},
        Khurshid Alam\orcidlink{0009-0003-3344-8629}\IEEEauthorrefmark{1},
        Donglin Wang\IEEEauthorrefmark{2},
        Hans D. Schotten\orcidlink{0000-0001-5005-3635}\IEEEauthorrefmark{1}\IEEEauthorrefmark{2}
    }
    \IEEEauthorblockA{
        \IEEEauthorrefmark{1}
        Intelligent Networks, German Research Center for Artificial Intelligence (DFKI GmbH), Kaiserslautern, Germany\\
        Email: \{qiuheng.zhou, mohammad\_asif.habibi, khurshid.alam, hans\_dieter.schotten\}@dfki.de
    }
    \IEEEauthorblockA{
        \IEEEauthorrefmark{2}
        Institute for Wireless Communication and Navigation, RPTU Kaiserslautern-Landau, Kaiserslautern, Germany\\
        Email: \{donglin.wang, schotten\}@rptu.de
    }
}

\usepackage{eso-pic}
\AddToShipoutPictureBG*{%
  \AtPageUpperLeft{%
    \raisebox{-1.15cm}{\makebox[\paperwidth][c]{\parbox{0.86\paperwidth}{\centering\scriptsize
    This is the author's accepted version of a paper accepted for publication at the 2026 IEEE Globecom Workshops (GC Wkshps).\\
    \copyright~2026 IEEE. Personal use of this material is permitted. Permission from IEEE must be obtained for all other uses, in any current or future media, including reprinting/republishing this material for advertising or promotional purposes, creating new collective works, for resale or redistribution to servers or lists, or reuse of any copyrighted component of this work in other works.}}}%
  }%
}

\begin{document}
\maketitle

\begin{abstract}
Selective duplication can improve deadline delivery over terrestrial network
(TN) and high-altitude platform station (HAPS) paths for an unmanned aerial
vehicle (UAV), but changes both queues and the feedback available for later
decisions. We propose an online forecast-anchored residual controller that
corrects action-specific deadline risks using delayed terminal outcomes of
executed actions. Duplication is calibrated as a separate action, accounting
for its joint deadline outcome. A finite-horizon failure budget guides
redundancy allocation, while a pending-exposure guard limits single-path
transmissions near the integer failure limit. In a synthetic study with
disjoint evaluation seeds and a $0.99$ target, post-calibration pooled
reliability reaches $0.9913$ with 23.0--41.7\% less duplication overhead than
absolute-risk, forecast-only, and always-duplicate comparators that also meet
the pooled study criterion. A separate measured-channel study connects gated
recurrent unit forecasts to forecast-only and absolute-risk queue--feedback
loops. In short ns-3 5G-LENA replays without retuning, residual and absolute
risk yield equal pooled reliability and similar mean overhead. Although no
tested method meets the target under shared impairment, both adaptive
controllers achieve observed reliability close to always duplicate with about
36\% less duplication overhead.
\end{abstract}


\section{Introduction}

Beyond-visual-line-of-sight missions for unmanned aerial vehicles (UAVs)
multiplex safety, coordination,
perception, and bulk traffic. Connectivity alone is insufficient when a packet
arrives after its task deadline. Measurements across cellular, aerial-mesh, and
low Earth orbit (LEO) links confirm that heterogeneous round-trip times (RTTs),
reordering, and buffering can break
service continuity even while another path remains reachable
~\cite{baltaci2026multiconnectivity}.

We study a multi-homed UAV or airborne gateway with concurrent terrestrial
network (TN) and high-altitude platform station (HAPS) paths. TN is faster but
more volatile; HAPS is a slower, lower-rate coverage path. Duplication can mask
either failure, but it also occupies both first-in, first-out (FIFO) servers and
changes later queue
states. Moreover, only the selected action returns feedback, after a
path-dependent delay. Neither choosing the best forecast nor multiplying marginal
failure probabilities captures this joint deadline outcome.

Our residual controller starts from a deadline-risk forecast for each action.
Feedback updates action-conditional residuals, and a finite-horizon failure
budget guides when to spend redundancy. A pending-exposure guard switches
eligible packets to duplication when observed failures and unresolved
single-path packets reach the integer failure limit.

Predictive and deadline-aware multipath methods use channel, latency, buffer,
and remaining-time information
~\cite{guzman2019predictive,segura2022dynamic,john2023dmtp,kang2025dart};
non-terrestrial network (NTN) work adds learned path scheduling
~\cite{machumilane2023ntn,maiti2023ntn}, and
field studies expose service-continuity gaps
~\cite{alvarezmerino2026paaf,baltaci2026multiconnectivity}. Service-level
agreement (SLA)-aware TN--NTN
steering optimizes aggregate latency, loss, and penalties
~\cite{navidan2026sla}; DualSteer uses packet loss rate (PLR) and RTT state with a
deep Q-network (DQN) to select one
downlink path~\cite{jeon2026dualsteer}. Our controller instead models duplication
as a queue-coupled action with deadlines and delayed feedback.
Conformal methods address expected-loss control~\cite{angelopoulos2024crc},
cost-aware online subset selection with limited feedback~\cite{gollapudi2026selection},
and action-conditional risk-averse decisions~\cite{zhu2026actionconditional}.
Our focus is empirical feedback correction for packet duplication in a queueing
system.

The 3rd Generation Partnership Project (3GPP) Technical Specification (TS)
23.501 defines service-dependent packet-delay budgets and packet-error
semantics~\cite{etsi23501}; TS~22.261 covers simultaneous terrestrial and
satellite access~\cite{etsi122261}, while Release 17 lacks NTN dual active
protocol stack (DAPS) handover~\cite{etsi138300}. We therefore place the
controller above radio resource control (RRC) mobility. A
multipath transport~\cite{ietfmpquic21} or programmable gateway can enforce
packet actions.

We evaluate the residual controller on disjoint seeds in a synthetic queueing
study and replay ns-3 5G-LENA traces to examine sensitivity to radio conditions.
Our earlier channel-prediction study compared Transformer and gated recurrent
unit (GRU) models~\cite{zhou2024transformer}. Using separately trained GRU
checkpoints, we integrate forecasts from measured TN channel state information
(CSI) with forecast-only and absolute-risk controllers, a synthetic risk
adapter, and a synthetic HAPS path.

\begin{figure*}[t]
    \centering
    \includegraphics[width=0.85\textwidth]{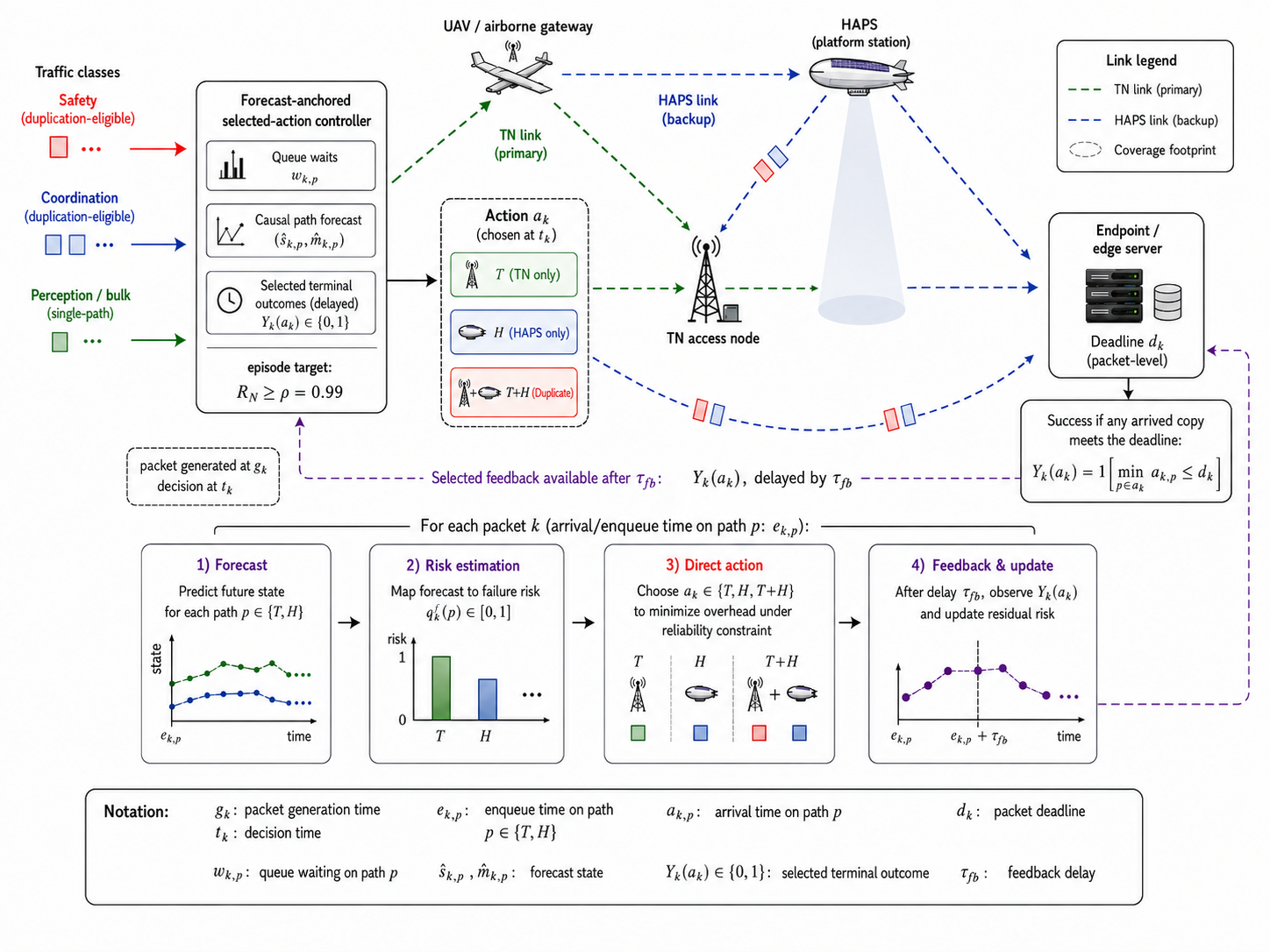}
    \caption{Closed-loop system model. Safety and coordination packets may use
    TN, HAPS, or both; perception and bulk traffic remain single-path. Queue
    waits and decision-time forecasts drive each action, while only the selected
    terminal outcome returns after path-dependent delay. Duplication changes
    both future queues and the evidence available to residual risk calibration.}
    \label{fig:system-model}
\end{figure*}

\section{System Model and Objective}

Figure~\ref{fig:system-model} gives the system overview; we next formalize its
packet, queue, and feedback dynamics.

\subsection{Packet and Queue Dynamics}

Packet $k$ is generated at $g_k$, has size $b_k$ bytes, absolute deadline $d_k$
(generation time plus its delay budget), and action set
\begin{equation}
\mathcal A_k=\{T,H,T{+}H\},
\end{equation}
where $T$ and $H$ denote TN and HAPS; $T{+}H$ is removed for
duplication-ineligible traffic. Each path is a FIFO server driven by a
piecewise-constant latent regime. If a copy enters path $p$ at $e_{k,p}$, its
arrival time is
\begin{align}
s_{k,p}&=\max\{e_{k,p},n_p\},\\
a_{k,p}&=s_{k,p}+\frac{8b_k}{1000R^{(e)}_{k,p}}
          +\tau^{(e)}_{k,p}+\eta^{(e)}_{k,p},
\end{align}
where times are in milliseconds, $R^{(e)}_{k,p}$ is the enqueue-time rate in
Mbit/s, and $\tau^{(e)}_{k,p}+\eta^{(e)}_{k,p}$ is the path delay.
Enqueueing sets server availability $n_p$ to
$s_{k,p}+8b_k/(1000R^{(e)}_{k,p})$; propagation does not occupy the server.
A packet succeeds when any selected copy arrives by $d_k$. All transmitted
copies, including late or lost copies, count toward overhead.
The controller receives only the terminal packet outcome of its selected
action, after a path-dependent feedback delay.

At decision time $t_k$, a deployable policy sees queue waits and forecast
records whose source cutoff and availability do not exceed $t_k$. For path
$p$, the decision-time forecast supplies success probability $\widehat s_{k,p}$ and
conditional mean delivery time $\widehat m_{k,p}$, including serialization and
path delay but excluding queue wait. The forecast-only baseline uses
\begin{align}
q_k^{\rm f}(p)&=1-\widehat s_{k,p}
\mathbf 1\{t_k+w_{k,p}+\widehat m_{k,p}\le d_k\},\\
q_k^{\rm f}(T{+}H)&=q_k^{\rm f}(T)q_k^{\rm f}(H).
\label{eq:forecast-risk}
\end{align}
The product in~\eqref{eq:forecast-risk} is an independence approximation. It
serves as the forecast-only comparator. The residual controller corrects its
action-specific error with feedback.

\subsection{Reliability-Constrained Objective}

For $N$ duplication-eligible packets, let $Y_k(a_k)=1$ denote on-time
delivery. We seek low duplication overhead
\begin{equation}
O=\frac{\mathcal B_{\rm dup}}{\mathcal B_{\rm orig}},
\end{equation}
with the episode reliability objective
\begin{equation}
R_N=\frac{1}{N}\sum_{k=1}^{N}Y_k(a_k)\ge\rho,\qquad \rho=0.99.
\label{eq:target}
\end{equation}
We use $\rho=0.99$ as an illustrative operating point, permitting at most nine
failures among 999 eligible packets. 3GPP reliability requirements depend on
the service~\cite{etsi23501}. The controller targets
Eq.~\eqref{eq:target}, while evaluation reports both pooled reliability and
individual-episode compliance. The eligible count $N$ is known at activation,
as in a scheduled telemetry batch; changing $\rho$ changes $B=(1-\rho)N$.
Here $\mathcal B_{\rm orig}$ includes one original copy of every traffic packet,
including duplication-ineligible classes, and $\mathcal B_{\rm dup}$ counts
extra copies. Thus always duplicating eligible packets gives $O\approx0.505$,
their original-byte share. Comparisons use the same $\rho=0.99$ and study-level
criterion, not equal achieved reliability.

\section{Forecast-Anchored Risk Calibration}

\subsection{Selected-Action Residual Correction}

The decision-time state bin $x_k$ contains traffic class, duplication eligibility,
directed TN/HAPS queue bins, and directed forecast-risk bins. Calibration uses
the available terminal outcomes. Queue waits use edges 10 and 50~ms; forecast failure risks
use edges 0.05 and 0.20, separately for TN and HAPS. These coarse three-level
partitions separate queue wait and forecast risk while limiting sample
fragmentation. In the synthetic study, decision-time waits remain in the lowest
queue bin (Sec.~\ref{sec:support}). With two eligible traffic classes, the full
Cartesian space has at most $2\times3^4=162$ eligible bins, although only bins
visited by the trajectory require support. In eligible low-support bins, the
warm start draws $T/H/(T{+}H)$ uniformly until all three actions have 20 available
terminal outcomes. Other eligible
decisions use $0.4/0.4/0.2$; ineligible traffic uses $T/H$ with $0.5/0.5$.

Version $v$ labels a shared calibration epoch, not an action-selection policy:
warm-start and controller outcomes within $v$ update risks, and epochs are
never pooled. For each available selected outcome $i$, bin $x$, and action
$a$, define the forecast residual
\begin{equation}
r_i(a)=[1-Y_i(a)]-q_i^{\rm f}(a).
\end{equation}
Let $\mathcal I_{v,x,a}(k)$ contain those outcomes available before decision
$k$. Once it contains at least 20 samples, the online action-risk score is
\begin{equation}
q^{\rm r}_{k,v,x}(a)=\left[q_k^{\rm f}(a)+\frac{1}{|\mathcal I|}
\sum_{i\in\mathcal I_{v,x,a}(k)}r_i(a)\right]_{[0,1]}.
\label{eq:residual-risk}
\end{equation}
The 20-sample floor balances repeated observations against sparse coverage.
Support membership is fixed by warm-start terminal counts: every admissible
action must reach the floor. Controller outcomes update risk estimates but do
not expand this support domain. In unsupported or out-of-partition states,
eligible packets are duplicated and ineligible traffic uses TN.
Duplicate residuals come only from packets actually sent on both paths,
capturing observed dependence, coupled queues, and on-time delivery by either
copy.

The absolute-risk comparator replaces~\eqref{eq:residual-risk} with an
empirical failure-risk estimate with one pseudo-failure,
\begin{equation}
q^{\rm d}_{v,x}(a)=\frac{F_{v,x,a}+1}{N_{v,x,a}+1},
\label{eq:direct-risk}
\end{equation}
where $F_{v,x,a}$ and $N_{v,x,a}$ count selected failures and outcomes.

\subsection{Finite-Horizon Failure Budget}

The episode failure allowance is $B=(1-\rho)N$. Immediately before eligible
decision $k$, let $\mathcal D_k$ contain completed controller actions and let
$F_k=\sum_{i\in\mathcal D_k}(1-Y_i(a_i))$ be their observed failure count.
With $M_k=N-k+1$ eligible decisions including the current packet, the
remaining-budget risk cap is
\begin{equation}
\gamma_k=\left[\frac{B-F_k}{M_k}\right]_{[0,1]}.
\label{eq:cap}
\end{equation}
The controller chooses
\begin{equation}
a_k^*=\arg\min_{a\in\mathcal A_k:q^{\rm r}_{k,v,x_k}(a)\le\gamma_k}c(a),
\label{eq:selector}
\end{equation}
where $c(T)=c(H)=1$ and $c(T{+}H)=2$. If no action satisfies the cap, the
controller selects the lowest-risk action, equivalently the smallest excess
above $\gamma_k$. Equal-cost admissible actions and equal-risk over-cap
actions follow the fixed order $T$, $H$, then $T{+}H$.

Let $L=\lfloor B\rfloor$ be the target-compliant integer failure limit.
Base budget protection forces $T{+}H$ when $F_k\ge L$.
The pending-exposure guard extends this condition to $F_k+S_k\ge L$, where
$S_k$ counts unresolved single-path packets. Pending duplicates are excluded
from $S_k$ by design; their terminal failures still increment $F_k$.
The cap allocates the continuous budget $B$; protection uses its integer limit
$L$. Once observed failures reach $L$, all subsequent eligible packets are
duplicated.

\section{Experimental Methodology}

\subsection{Simulation and Comparators}

The primary experiment uses a deterministic discrete-event simulator with
preassigned packet-loss potential outcomes. HAPS is an asymmetric NTN
backup-path instance. Its nominal/degraded states have total path delays
27/48~ms, rates 15/5~Mbit/s, and loss probabilities
$0.02/0.15$; TN uses 9/19~ms, 40/10~Mbit/s, and $0.01/0.12$.
Outage makes a path unavailable; failed copies still occupy FIFO service at
1~Mbit/s.
These are synthetic end-to-end delays, not altitude-derived propagation.
Both paths start nominal and evolve every 25~ms. Transition probabilities
(nominal-to-degraded, degraded-to-nominal, degraded-to-outage,
outage-to-degraded) are $(.02,.15,.02,.25)$ for TN and
$(.01,.10,.01,.20)$ for HAPS; remaining probability stays in the current state.
Successful feedback arrives with the packet, without additional acknowledgment
delay. This optimistic assumption can temporarily favor successes among
available outcomes.
Random-loss feedback arrives at the later of departure plus 50~ms and deadline;
an unavailable path reports failure immediately.

The synthetic forecast generator observes regime labels every 25~ms with
TN/HAPS accuracies $0.90/0.85$ and projects them with the transition model.
Success-logit and log-delivery-time noise have standard deviations $0.15/0.08$.

The traffic tuples (interval, bytes, deadline) are safety
$(50\,\mathrm{ms},500,50\,\mathrm{ms})$, coordination
$(100\,\mathrm{ms},750,100\,\mathrm{ms})$, perception summary
$(125\,\mathrm{ms},1200,250\,\mathrm{ms})$, and bulk
$(200\,\mathrm{ms},1500,1000\,\mathrm{ms})$; only the first two are
duplication-eligible. All classes start together in each phase, without jitter;
simultaneous decisions process safety before coordination. Over 33.3~s, they
generate 1,433 controller packets, including 999
eligible packets, giving reliability resolution $1/999$.

We compare four methods: the proposed residual controller, absolute risk
(Eq.~\eqref{eq:direct-risk}), forecast-only, and always duplicate.
Residual and absolute risk both use base protection and the pending-exposure
guard. In the figures and tables, they are labeled ``Forecast + selected
residual'' and ``Absolute risk + guard''; ``Forecast horizon'' denotes
forecast-only.
At each seed, all methods use the same latent traces, traffic, forecast inputs,
and preassigned packet-loss potential outcomes, while each method is simulated
independently. The residual and absolute-risk methods also use identical
randomized warm-start decisions and terminal outcomes; only their risk
representation differs.

Development studies selected the risk representation, support floor, and guard;
the final method and comparison protocol were fixed before 30 disjoint
confirmation seeds. Each adaptive synthetic run first executes a 30-s randomized
warm start (1,290 decisions, 900 eligible). Reported $R$ and $O$ refer to the
subsequent controller phase; warm-start outcomes and bytes are separate.

\subsection{Statistical Protocol and Sensitivity Evaluation}

The confirmation set contains 30 episodes and 29,970 eligible packets per method. The
episode is the resampling unit. The same 20,000 bootstrap resamples give each
method's fifth-percentile one-sided lower bound $\underline R$; the study-level
decision requires $\underline R\ge0.99$. Paired overhead differences use these
resamples and a Bonferroni one-sided upper bound over
the three comparators. Episode pass counts and the worst episode
separately assess Eq.~\eqref{eq:target}. Post-hoc Brier score and expected
calibration error (ECE), with edges $\{0,.01,.02,.05,.10,.20,.50,1\}$, use all
29,970 selected eligible actions, including fallback. The diagnostic score uses
Eq.~\eqref{eq:residual-risk} when the selected action has 20 available outcomes
(28,102 actions), otherwise $q^{\rm f}$. This score is also logged for fallback,
without changing its action. Paired episode bootstraps summarize the
Brier-score difference.

The measured-CSI study tests forecast-only and absolute-risk controllers.
A 50-ms radio-risk event uses the tenth
percentile of source-training CSI. Source-validation outcomes set predictor
cutoffs and add-one risk scores for predicted low- and high-quality groups.
Saved GRU-ensemble and last-observation persistence forecasts drive 2,042-window source-test
and 836-window target-flight suffixes at 10-ms spacing: 20.42/8.36~s with
614/252 eligible packets. Both suffixes reuse the 20.42-s source-validation
warm start and its predictor cutoffs and risk scores.
Realized CSI sets TN risk; the action changes queues and only its delayed
outcome updates the controller. HAPS remains synthetic. Ten paired HAPS
realizations share each measured TN suffix, with always duplicate as a
reference.

For external sensitivity, ns-allinone-3.47 with 5G-LENA New Radio (NR) v4.2
~\cite{ns3allinone347,cttc5glena} emits ten paired 3.5-GHz urban macro (UMa) TN
and 2-GHz NTN-Rural trace sets. Each 100-ms window supplies loss fraction and
90th-percentile delay. Loss $\ge0.5$ marks outage; smaller nonzero loss or delay
above 10/35~ms (TN/NTN) marks degradation. These states feed the same noisy
forecast model. A 1-Gbit/s replay server avoids reimposing the radio
serialization already present in observed delays.
Actions change replay queues and feedback, not the recorded ns-3 radio schedule.
The independently generated radio traces are replayed first alone, then with
a shared overlay. Outside an ongoing outage, each window starts an outage with
probability $0.005$; otherwise degradation is applied with probability $0.02$.
An outage lasts four windows; shared degradation intentionally caps TN/HAPS
service rates at 10/5~Mbit/s. Each run uses the same 30-s support-directed warm-start
rule (900 eligible packets), then a 5-s controller phase with 150 eligible
packets. The residual controller runs without retuning.

\begin{figure*}[t]
    \centering
    \includegraphics[width=0.96\textwidth]{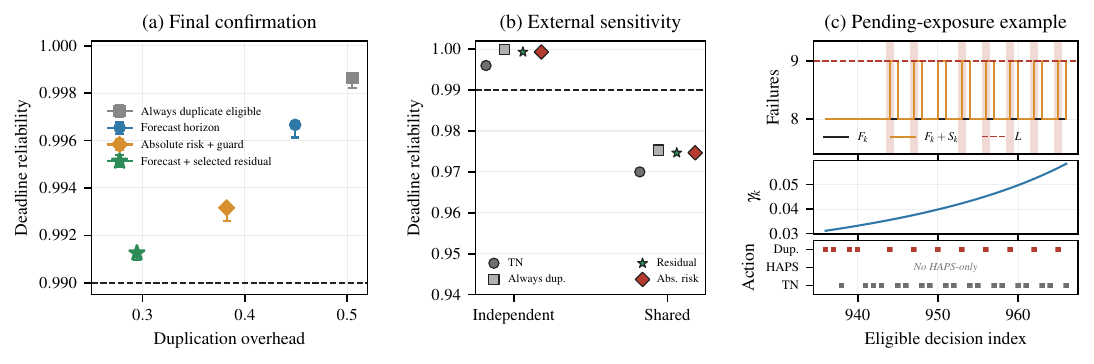}
    \caption{(a) Final seed-disjoint reliability--overhead confirmation;
    (b) 5G-LENA independent/shared dependence sensitivity; and (c) absolute-risk
    pending-exposure example. Reliability axes in (a) and (b) are
    truncated near the $0.99$ target.}
    \label{fig:direct-frontier}
\end{figure*}

\section{Results}

\begin{table}[t]
\centering
\caption{Final seed-disjoint confirmation. $\underline R_{.95}$ is the one-sided episode-bootstrap lower bound; Pass counts episodes with $R_N\geq0.99$; $O$ is post-calibration overhead.}
\label{tab:long-main}
\scriptsize
\setlength{\tabcolsep}{2.1pt}
\begin{tabular}{lrrrr}
\toprule
Method & $R$ & $\underline R_{.95}$ & Pass & $O$ \\
\midrule
\textbf{Forecast + selected residual} & 0.9913 & \textbf{0.9910} & 25/30 & 0.2944 \\
Absolute risk + guard & 0.9932 & \textbf{0.9926} & 29/30 & 0.3822 \\
Forecast horizon & 0.9967 & \textbf{0.9961} & 30/30 & 0.4491 \\
Always duplicate eligible & 0.9986 & \textbf{0.9982} & 30/30 & 0.5051 \\
\bottomrule
\end{tabular}
\end{table}

\subsection{Reliability--Overhead Comparison}

Table~\ref{tab:long-main} and Fig.~\ref{fig:direct-frontier}(a) report the
synthetic study, with pooled reliability $R$, overhead $O$, and error bars
ending at $\underline R_{.95}$. The residual controller reaches $R=0.9913$,
$\underline R_{.95}=0.9910$, and
$O=0.2944$. Twenty-five of 30 episodes individually satisfy $R_N\ge0.99$, and
the worst reaches $0.9890$. Absolute risk
reaches $R=0.9932$ at $O=0.3822$ and passes 29/30 episodes. The comparison
shows a reliability--overhead tradeoff: absolute risk provides a larger reliability
margin, while residual calibration uses 23.0\% less overhead at the common
$\rho=0.99$ operating point. Both pass the study criterion; the paired
familywise overhead upper bound is $-0.0569$.

Forecast-only reaches $(R,O)=(0.9967,0.4491)$, and always duplicate reaches
$(0.9986,0.5051)$. Residual control reduces their overheads by 34.4\% and
41.7\%, with familywise upper bounds $-0.1264$ and $-0.1827$, respectively.
All three comparators also meet the pooled study criterion.

Warm start gives $R=0.9736$ and $O=0.1288$; one warm start plus one controller
batch gives $R=0.9829$ and $O=0.2160$. Amortization gives $O=0.2692$ for five
controller batches and $0.2807$ for ten. Cold start remains below target,
and cross-mission transfer remains untested for the residual controller.

A separate 30-seed, 999-eligible-packet absolute-risk development ablation
retains base budget protection in both arms. Adding pending-exposure protection
raises passes from 28/30 to 30/30: $(R,O)$ changes from $(0.9934,0.3876)$ to
$(0.9935,0.3893)$. This isolates its $0.0017$ overhead cost.
Figure~\ref{fig:direct-frontier}(c) shows the earliest paired example: at eligible
decision 944, $F_k=8$ and one pending single action make $F_k+S_k=L=9$;
duplication is selected and succeeds. Seventeen activations occur in the final
56 decisions.

\subsection{Support Sensitivity and Measured Prediction}
\label{sec:support}

\begin{table}[t]
\centering
\caption{Absolute-risk development sensitivity: 30 episodes with 150 eligible
packets each. No arm uses pending-exposure protection; $O$ is post-calibration.}
\label{tab:sensitivity-csi}
\scriptsize
\begin{tabular}{lrrr}
\toprule
Min. outcomes & $R$ & Pass & $O$ \\
\midrule
10 & 0.9944 & 29/30 & 0.3886 \\
20 & 0.9947 & 30/30 & 0.4006 \\
50 & 0.9949 & 29/30 & 0.4102 \\
20, no budget protection & 0.9922 & 19/30 & 0.3552 \\
\bottomrule
\end{tabular}
\end{table}

Table~\ref{tab:sensitivity-csi} uses 30 separate 150-eligible-packet development
episodes. With absolute risk, raising the support floor from 10 to 50 changes
$R$ from $0.9944$ to $0.9949$ and $O$ from $0.3886$ to $0.4102$.
Here the fourth row removes base budget protection ($F_k\ge L$);
none of these arms uses pending-exposure protection. The 19/30 passes therefore
concern base protection, not the pending guard.

Residual warm starts average 11.77 visited eligible bins and 2.87 supported
bins, covering 85.2\% of 29,970 eligible controller decisions. Base and pending protection
select 5,238 of 12,619 in-support duplicates under residual calibration, versus
418 of 18,271 under absolute risk. Fewer risk-based duplicates (7,381 versus
17,853) thus accompany more protection duplicates. Both methods fall back on the same 4,431
eligible decisions (14.8\%). Decision-time waits stay in the lowest queue bin
in this synthetic study. Matched traffic classes and forecasts therefore give
identical bins, and both methods use the same warm-start support counts.

Across all 29,970 selected actions, including fallback, the diagnostic score
reduces Brier score from
\ForecastAnchorBrier{} to \ResidualRiskBrier{} and fixed-bin ECE from
\ForecastAnchorECE{} to \ResidualRiskECE{}. Its paired Brier difference is
$\ResidualBrierDelta{}$ (95\% interval
$[\ResidualBrierDeltaLower{},\ResidualBrierDeltaUpper{}]$), supporting better
on-policy empirical calibration for the selected actions.

With forecast-only control, GRU forecasts lower overhead relative to persistence
from $0.3849$ to $0.3741$ on source-test (paired 95\% interval
$[-0.0126,-0.0089]$) and from $0.4606$ to $0.4556$ on target-flight
($[-0.0093,-0.0010]$). Reliability remains close: on source-test, GRU reaches
$0.9893$ and persistence $0.9894$; both reach $0.9897$ on target-flight.
Absolute-risk estimates rely on terminal outcomes after warm start. With that
controller, the two predictors give similar overheads and paired intervals
that cross zero. Neither tested controller reaches pooled $0.99$, whereas
always duplicate reaches $0.9933$ on source-test and $0.9925$ on target-flight,
locating the shortfall in adaptive decisions rather than physical reachability.

\subsection{External Dependence and Reachability}

\begin{table}[t]
\centering
\caption{5G-LENA dependence sensitivity. Shared impairment is an overlay; adaptive-method $O$ is post-calibration.}
\label{tab:external-dependence}
\scriptsize
\setlength{\tabcolsep}{2.4pt}
\begin{tabular}{llrrr}
\toprule
Condition & Method & $R$ & Pass & $O$ \\
\midrule
Independent radio & TN only & 0.9960 & 8/10 & 0.0000 \\
Independent radio & Always duplicate eligible & 1.0000 & 10/10 & 0.5058 \\
Independent radio & Forecast + selected residual & 0.9993 & 10/10 & 0.2793 \\
Independent radio & Absolute risk + guard & 0.9993 & 10/10 & 0.2756 \\
Shared impairment & TN only & 0.9700 & 6/10 & 0.0000 \\
Shared impairment & Always duplicate eligible & 0.9753 & 8/10 & 0.5058 \\
Shared impairment & Forecast + selected residual & 0.9747 & 8/10 & 0.3211 \\
Shared impairment & Absolute risk + guard & 0.9747 & 8/10 & 0.3253 \\
\bottomrule
\end{tabular}
\end{table}

In the independent-radio control (Table~\ref{tab:external-dependence}), the
residual controller reaches $R=0.9993$ in 10/10 pairs at $O=0.2793$;
absolute risk reaches the same reliability at $O=0.2756$, versus
$R=1.0000$, $O=0.5058$ for always duplicate. TN alone already exceeds the pooled
target ($R=0.9960$) at zero duplication overhead, with 8/10 pair-level passes.
Support fallback and integer protection still add duplicates, so this condition
does not establish an overhead advantage over fixed TN.
Of 1,500 residual decisions, 276 (18.4\%) use support fallback duplication.
The 483 in-support duplicates comprise 125 cap-feasible selections, six
over-cap minimum-risk selections, 94 base-protection selections, and 258
pending-guard selections. Here $N=150$ gives $B=1.5$ and $L=1$: protection
accounts for 352/483 in-support duplicates. In 257 of 258 pending-guard
activations, a coordination packet follows a safety decision at the same
timestamp.

Under shared impairment, residual and absolute risk each incur 38 failures
among 1,500 eligible packets versus 37 for always duplicate, with 36.5\% and
35.7\% less duplication overhead, respectively. All three pass 8/10 pairs;
no evaluated policy meets the pooled target.

Across both conditions, paired overhead effects vary in sign and magnitude,
leaving mean residual and absolute-risk overheads nearly equal. These effects
reflect both risk selection and integer protection: an initial action changes
pending exposure, subsequent queues, feedback, and calibration.
The synthetic-study efficiency advantage is not reproduced in these short
replays; radio and horizon effects are confounded.

\section{Conclusion}

In the synthetic TN/HAPS study, forecast-anchored residual control meets the
pooled $\rho=0.99$ criterion with 23.0--41.7\% less post-calibration overhead
than three comparators that also meet it; 25/30 episodes comply individually.
Compared with absolute risk, the residual controller selects fewer risk-based
duplicates but more protection duplicates. Measured-CSI tests cover forecast-only
and absolute-risk control.
Short 5G-LENA replays do not reproduce the efficiency gain, with radio and
horizon effects confounded. Independent replay still incurs fallback and
protection duplication despite TN alone meeting the target.

Because warm-start reliability is below target, deployment would require
reusable calibration or protected initialization. Separate development data
should set queue bins relative to deadlines, risk bins balancing resolution
and coverage, timeouts, and support floors. Without validated transfer,
fresh, version-isolated calibration is needed. Field validation requires
measured block-error rates, acknowledgments, HAPS traffic, and enforcement
through Multipath QUIC (MPQUIC), Multipath TCP (MPTCP), or another gateway.
Congestion control, reordering, handover interruption, and standby energy remain
outside the model. For open-ended missions, queues and calibration could persist
across packet-count windows, with outcomes charged to their original window;
reliability and overhead remain untested.

\section*{Acknowledgment}
This work was supported by the German Federal Ministry of Research, Technology,
and Space (BMFTR): Open6GHub+ (\emph{16KIS2402K}) and 3D-NET
(\emph{16KIS2719}).

\bibliographystyle{IEEEtran}
\bibliography{bibliography_camera_ready}

\end{document}